\documentclass[11pt,letterpaper]{article}
\usepackage[margin=0.95in]{geometry}

\usepackage{graphicx,tabularx}
\usepackage{amsmath,amssymb,amsthm,mathtools}

\usepackage{algorithm}
\usepackage{algpseudocode}
\usepackage{microtype}
\usepackage{cite}
\usepackage{xcolor}
\usepackage{booktabs}
\usepackage{placeins}
\usepackage[hidelinks]{hyperref}
\usepackage[capitalise,nameinlink]{cleveref}
\makeatletter
\providecommand{\theHALG@line}{}
\renewcommand{\theHALG@line}{\thealgorithm.\arabic{ALG@line}}
\makeatother
\crefname{algorithm}{algorithm}{algorithms}
\Crefname{algorithm}{Algorithm}{Algorithms}
\hypersetup{pdftitle={Learning a Shared Beam-Pair Subset with Beamforming Gain Guarantees},
pdfauthor={Allahkaram Shafiei, Quan Zhou, Ming Zeng},
 pdfkeywords={Beam training, codebook design, conformal prediction, millimeter-wave communications, risk control}}

\newtheorem{theorem}{Theorem}
\newtheorem{proposition}[theorem]{Proposition}
\newtheorem{lemma}[theorem]{Lemma}

\theoremstyle{definition}

\newtheorem{remark}{Remark}

\newcommand{\cA}{\mathcal{A}}

\newcommand{\Prob}{\mathbb{P}}

\newcommand{\Lhat}{\widehat{L}}
\newcommand{\Bin}{\operatorname{Bin}}
\newcommand{\ind}{\mathbf{1}}

\title{Learning a Shared Beam-Pair Subset with Beamforming Gain Guarantees}

\author{Allahkaram Shafiei\thanks{Department of Computer Science, Faculty of Electrical Engineering, Czech Technical University in Prague, Czechia. Email: \texttt{shafiall@fel.cvut.cz}.}
\and Quan Zhou\thanks{School of Mathematical Sciences, Suzhou University of Science and Technology, China. Corresponding author: \texttt{zhouquan19971@gmail.com}.}
\and Ming Zeng\thanks{Department of Electrical and Computer Engineering, Universit\'e Laval, Canada. Email: \texttt{ming.zeng@gel.ulaval.ca}.}}
\date{}

\begin{document}
\makeatletter
\let\@fnsymbol\@arabic
\makeatother
\maketitle
\begin{abstract}
We study how to learn offline a small subset of transmit–receive beam pairs that can be shared across users. 
Our approach is motivated by the observation that, even when the optimal beam pair varies across users, the same pair can be near-optimal for many of them. 
Our goal is to minimize the subset size while ensuring that,
for a new user, the subset contains a beam pair whose gain is
within $\epsilon$~dB of the full codebook optimum with
probability at least $1-\delta$.
We rank beam pairs offline using historical channel data and
use conformal calibration to determine the subset size.
We establish finite-sample coverage guarantees and derive
bounds on the learned subset size.
Once deployed, the same subset is probed for every user,
requiring neither user-specific side information nor online
model inference.

In a 28-GHz DeepMIMO study, probing a shared subset of 58 beam
pairs with noiseless pilots identified a 1~dB-near-optimal beam
pair for 95\% of test users, using 98.6\% fewer pilots per user
than exhaustive search. With noisy pilots at a reference signal-to-noise ratio (SNR) of
10~dB, the same subset yielded such a pair in 63.0\% of trials,
compared with 53.5\% for exhaustive search.
\end{abstract}

\section{Introduction}

{Beamforming codebook design plays a crucial role in millimeter-wave (mmWave) and higher-frequency wireless communication systems \cite{xue2024survey,ozkoc2022data}, where large antenna arrays are employed to compensate for severe propagation losses through highly directional beamforming. As the number of antennas at the transmitter and receiver increases, finer angular resolution generally requires larger beamforming codebooks, resulting in a rapidly growing number of candidate transmit–receive beam pairs. Exhaustively probing all these pairs can incur prohibitive beam training overhead. However, due to the spatial structure and statistical characteristics of the propagation environment, many beam pairs may be redundant in the sense that a relatively small subset can provide near-optimal beamforming gains for a large fraction of users. This motivates the design of a compact, environment-aware beam-pair subset that substantially reduces beam training overhead while providing statistical guarantees on the resulting beamforming gain loss.
}

We seek to learn offline a small
subset of transmit--receive beam pairs that can be shared across
users without requiring user-specific side information.
Each user probes all pairs in the shared subset and selects the
one with the highest measured gain. 
The proposed approach is interpretable and simple to deploy.
Online beam training requires
only probing the shared subset, without channel reconstruction,
model inference, or online optimization.
Restricting the search to
this subset, however, introduces a risk. On some channel
realizations, even the best pair in the subset may provide
substantially lower gain than exhaustive search.
The central question is therefore which beam pairs to include
in the shared subset and how many are needed to reduce probing
overhead while controlling the risk of a substantial loss in
beamforming gain.

\begin{figure}[htbp]
\centering
\includegraphics[width=0.72\linewidth]{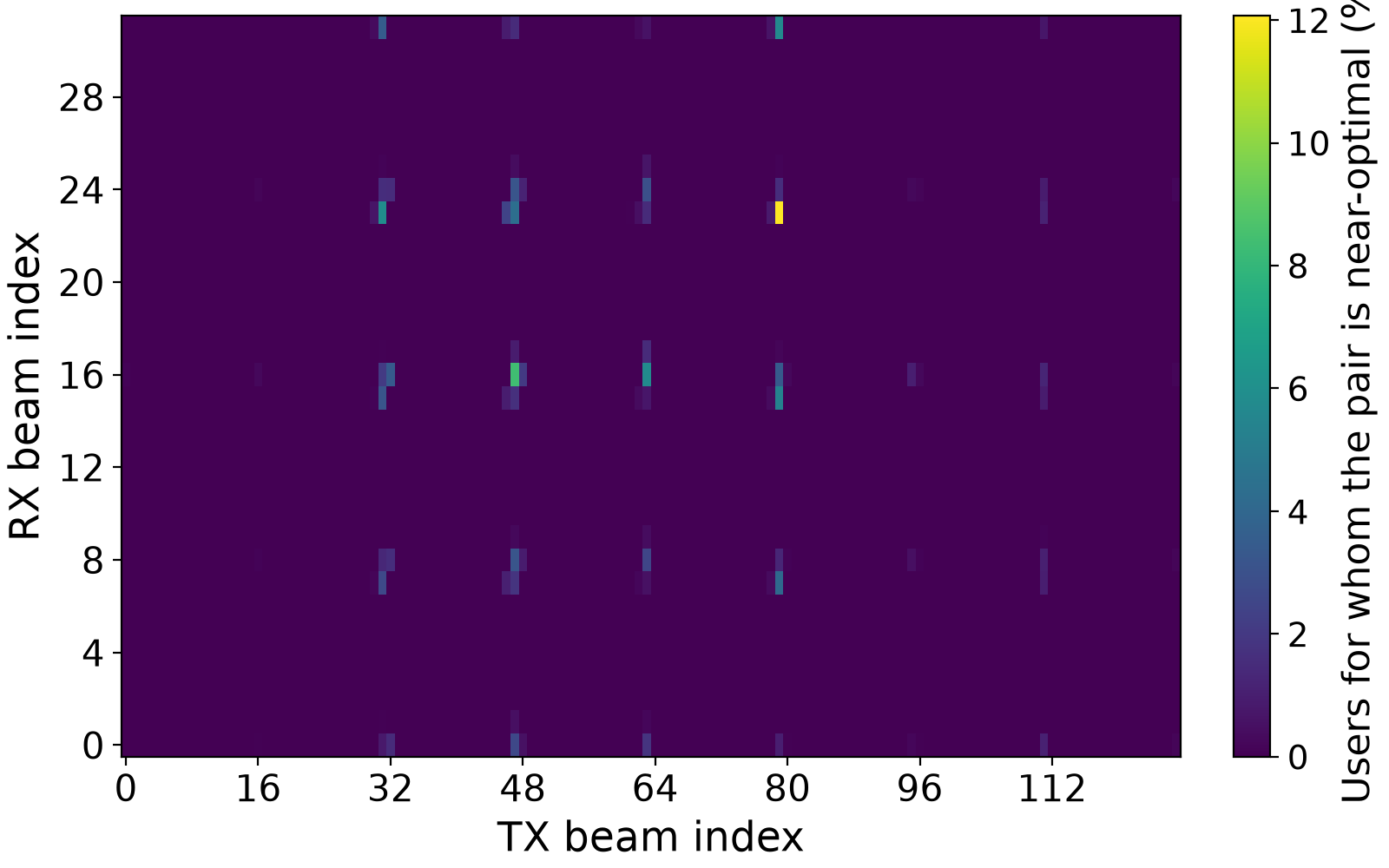}
\caption{Frequency of 1-dB-near-optimal beam pairs across
3,000 users in the DeepMIMO \texttt{O1\_28} scenario. Each cell
shows the percentage of users for whom the indicated transmit
and receive beams achieve a gain within 1~dB of that user's full-codebook optimum. A user can contribute to multiple cells.}
\label{fig:pair-frequency}
\end{figure}

Formally, let $\mathcal B$ denote the full set of beam pairs
formed from the transmit and receive codebooks.
We model the channel experienced by a randomly drawn user
as a realization $\theta\sim\mathcal P$, where $\mathcal P$
captures the variability in user locations and propagation
conditions within the service area.
For each beam pair $b\in\mathcal B$, let $G_\theta(b)$
denote its beamforming gain in dB under channel realization
$\theta$.
Given a gain tolerance of $\epsilon$~dB, we call a beam pair
$\epsilon$-near-optimal if its gain is within $\epsilon$~dB
of the full-codebook optimum for the same channel realization.
We define the coverage of a subset $\mathcal A\subseteq\mathcal B$
as the probability that it contains at least one such beam pair
for a new channel realization,
\begin{equation}\label{eq:cov}
\operatorname{Cov}(\mathcal A)
:=
\Pr_{\theta\sim\mathcal P}\!\left\{
\max_{b\in\mathcal A}G_\theta(b)
\geq \max_{b\in\mathcal B}G_\theta(b)-\epsilon
\right\}.
\end{equation}
Given an allowable miss probability $\delta\in(0,1)$,
our objective is
\begin{equation}\label{eq:intro-beam-subset}
    \underset{\mathcal A\subseteq\mathcal B}
        {\operatorname{min}}
    \quad |\mathcal A| \qquad
    \text{s.t.}
    \quad \operatorname{Cov}(\mathcal A) \ge 1-\delta.
\end{equation}
In words, our goal is to find the smallest shared beam-pair subset to probe, such that the subset contains an $\epsilon$-near-optimal pair with probability at least
$1-\delta$ over future channel realizations.
Fig.~\ref{fig:pair-frequency} illustrates the distribution of
near-optimal beam pairs in the DeepMIMO scenario studied in
Section~\ref{sec:experiments}. At a tolerance of $\epsilon=1$~dB,
near-optimal pairs cluster around a few transmit beams, each
associated with several receive beams. This motivates
selecting a small set of beam pairs that together cover a prescribed fraction of channel realizations.

Since the channel distribution is generally unknown, we learn
a shared beam-pair subset from historical channel realizations.
Our proposed method, Conformal Representative Subset (CRS)
selection, proceeds in two steps (Alg.~\ref{alg:crs}).
First, we rank the candidate beam pairs using the training realizations. We present several methods for constructing this ranking.
Second, we use a separate set of calibration realizations to determine how many pairs to retain. 
For each calibration realization, we check how far down the ranked list we must go to find a beam pair within $\epsilon$~dB of the best
gain found by exhaustive search. If the first such pair is fifth on the list, for example, keeping the top five pairs is sufficient for
that realization. We apply conformal calibration to these counts to determine how many of the highest-ranked beam pairs to retain.

For any ranking used in the first step, we establish two finite sample guarantees on the probability that the beamforming gain loss exceeds $\epsilon$~dB, corresponding to marginal and {\textit{probably approximately correct} (PAC,~\cite{park2020pac})} versions of the constraint in~\eqref{eq:intro-beam-subset}.
The marginal guarantee bounds the miss probability by $\delta$,
averaged over the calibration data and a new channel realization.
The PAC guarantee addresses the setting in which we calibrate once and reuse the learned subset across many channel realizations.

Our analysis applies to any finite set of candidates whose performance can be evaluated on each decision instance. In beam training, the candidates are transmit--receive beam pairs, and each decision instance corresponds to a channel realization.
Our main contributions are as follows.
\begin{itemize}

\item \textbf{Learning a shared beam-pair subset.} We formulate the problem of minimizing the number of beam pairs probed per user subject to a prescribed gain-loss tolerance and coverage target. We develop a two-step offline algorithm that learns which beam pairs to probe through ranking and determines how many to probe through conformal calibration. The resulting subset is shared across users and requires no user-specific side information for its construction.

\item \textbf{Finite-sample guarantees on coverage and subset size.} For any ranking learned from the training data, we establish marginal and PAC coverage guarantees and bound the subset size selected by marginal calibration. We further show that, simultaneously for every subset size \(K\leq M\), the first \(K\) pairs in the greedy ranking achieve at least a \(1-1/e\) fraction of the best coverage attainable by any \(K\) candidate pairs, up to a finite-sample error, {where \(e\) is the base of the natural logarithm.}

\item \textbf{Evaluation on DeepMIMO channels.}
We evaluate CRS on 2,300 test users from the 28-GHz DeepMIMO~\cite{deepmimo} scenario. 
With noiseless pilots and 58 probes per user, Greedy CRS achieves
95.0\% empirical coverage at a 1~dB gain tolerance, compared with
90.5\% for mean-gain ranking, 65.6\% for a reinforcement-learning-based
codebook, and 62.6\% and 85.7\% for single- and two-branch
hierarchical search, respectively.
The shared subset uses 98.6\% fewer pilots per user than
exhaustive search over all 4,096 beam pairs. We also compare
greedy and frequency rankings, examine how the choice of
calibration rule affects subset size, and evaluate beam
selection with noisy pilots.
\end{itemize}

Table~\ref{tab:notation} summarizes the notation used throughout the paper.
\begin{table}[htbp]
\centering
\caption{Essential Notation}
\label{tab:notation}
\begin{tabularx}{\columnwidth}{@{}l>{\raggedright\arraybackslash}X@{}}
\hline
Symbol & Description \\
\hline
$\theta \sim \mathcal P$
    & Channel realization and its distribution \\
$\mathcal B$
    & Full set of candidate beam pairs \\
$G_\theta(b)$
    & Beamforming gain of pair $b\in\mathcal{B}$ in dB \\
$\epsilon$
    & Allowable gain loss in dB \\
$\delta$
    & Allowable miss probability \\
$\gamma$
    & Allowable failure probability for PAC calibration \\
$N_\epsilon(\theta)$
    & Set of $\epsilon$-near-optimal beam pairs for $\theta$ \\
$\mathcal A$
    & A subset of $\mathcal B$ \\
$\widehat{\mathcal A}$
    & Learned beam-pair subset via Alg.~\ref{alg:crs} \\
$\operatorname{Cov}(\mathcal A)$
    & Population coverage of $\mathcal A$ \\
\hline
$\mathcal D_{\mathrm{tr}},\mathcal D_{\mathrm{cal}}$
    & Training and calibration channel realizations \\
$N$
    & Number of calibration realizations \\
$(b_1,\ldots,b_M)$
    & Ranked list of $M$ distinct beam pairs \\
$S(\theta)$
    & Rank of the first $\epsilon$-near-optimal pair for $\theta$ \\
$\ell$
    & Prefix length of the ranked list \\
$\widehat L$
    & Prefix length selected by Alg.~\ref{alg:crs} \\
$K$
    & Probing budget \\
\hline
\end{tabularx}
\end{table}

\section{Related Work}\label{sec:related}

\paragraph{Efficient beam training.}
Several approaches have been proposed to reduce the number of
beam measurements required for beam alignment.
Compressed sensing exploits channel sparsity to recover the
channel matrix from a small number of measurements
\cite{marzi2016compressive}, allowing an exhaustive search over
beam pairs using the estimated channel.
Bayesian inference can be used to rank candidate beam pairs based
on user-specific information and restrict the search to the
top-$K$ candidates \cite{chege2025probabilistic}.
Hierarchical search progressively refines the search from
coarse to fine beams~\cite{xiao2016hierarchical}.
Its performance depends on whether the coarse measurements
identify angular regions containing near-optimal fine beams.

Another approach is to learn a small beamforming codebook
that can be shared across users \cite{zhang2021reinforcement}.
For example, \cite{luo2026digital} use a digital twin to learn
beamforming codebooks tailored to the propagation environment.
Similarly, \cite{ozkoc2022data} use channel data from the deployment
scenario to design a codebook that maximizes coverage probability
for a given codebook size.
Given predefined transmit and receive codebooks, we seek the smallest
shared subset of beam pairs that meets the coverage target.

\paragraph{Conformal prediction for beam selection.}
Recent work has applied conformal prediction to quantify the risk
associated with restricting the beam search to a subset of candidates.
SCAN-BEST~\cite{deng2026scan} uses a user's sub-6~GHz channel
estimate to construct a user-specific set of candidate mmWave beams.
It provides a marginal guarantee that the set contains an
$\epsilon$-near-optimal beam with probability at least $1-\alpha$.
The method selects the smallest threshold satisfying its calibration
criterion within a prescribed family of nested candidate sets.
Similarly, Su et al.~\cite{su2026post} construct user-specific
candidate sets and estimate the risk of missing the optimal beam
under a given probing budget.

We consider a different deployment setting in which a single subset
of transmit--receive beam pairs is learned offline and reused across
users. Constructing the probing list therefore requires no channel
estimates, location information, or preliminary measurements from
a new user. In addition to marginal coverage, we provide a
probably approximately correct (PAC) guarantee on the population
coverage of the learned subset. This guarantee is particularly
relevant when the same subset is deployed over many future channel
realizations.

\paragraph{Conformal calibration and maximum coverage.}
Our method builds on nested conformal prediction, which calibrates
a threshold over a family of nested sets~\cite{gupta2022nested}.
In our setting, a beam-pair ranking defines the nested sets, and
the calibration score is the rank of the first $\epsilon$-near-optimal
pair for a given channel realization. While calibration determines
how many pairs to retain, the ranking determines how much coverage
can be achieved with a given number of probes.

This distinction motivates our analysis of both calibration and
ranking quality. For a fixed ranking, we bound the calibrated prefix
length relative to the shortest prefix that meets the population
coverage target. To construct an effective ranking, we formulate
beam-pair selection at a fixed probing budget as a maximum coverage
problem and apply the classical greedy
algorithm~\cite{nemhauser1978analysis}. We then establish a
finite-sample guarantee comparing the coverage of the
first $K$ ranked pairs with the maximum coverage attainable by any
$K$ pairs in the full candidate set, simultaneously for all
admissible budgets $K$.

\section{Learning a Shared Beam-Pair Subset}
\label{sec:setup}

We divide the available channel realizations into a training set
$\mathcal D_{\mathrm{tr}}$ and a calibration set
$\mathcal D_{\mathrm{cal}}$.
Using $\mathcal D_{\mathrm{tr}}$, we construct a ranked list of
$M\leq|\mathcal B|$ distinct beam pairs $b_1,\ldots,b_M$ from
the full codebook $\mathcal B$.

The calibration procedure applies to any such ranking.
We therefore take the ranking as given here and describe how to
construct it in \cref{sec:orderings}.
Given this ranking, we use $\mathcal D_{\mathrm{cal}}$ to determine
how many of the top-ranked beam pairs to retain.

\subsection{Beam-Pair Ranking and Calibration Scores}

For a channel realization $\theta$, let $N_\epsilon(\theta)$
denote the set of $\epsilon$-near-optimal beam pairs in $\mathcal B$.
We say that a subset $\cA$ \emph{covers} $\theta$ if
$\cA\cap N_\epsilon(\theta)\neq\varnothing$. We define the calibration score $S(\theta)$
as the rank of the first $\epsilon$-near-optimal beam pair in the list:
\begin{equation}\label{eq:beam-hit-rank}
S(\theta)
=
\min\left\{j\in\{1,\ldots,M\}:b_j\in N_\epsilon(\theta)\right\}.
\end{equation}
If no ranked pair meets this tolerance, we set $S(\theta)=\infty$.
Intuitively, the first $\ell$ pairs contain an $\epsilon$-near-optimal beam pair for this channel realization $\theta$ when $S(\theta)\leq\ell$. We therefore use conformal calibration~\cite{gupta2022nested} to determine how many of the top-ranked beam pairs to retain.

Now suppose we are given $N$ calibration realizations, denoted as $\theta_j^{\mathrm{cal}}$ with $j\in[N]$.
For each calibration realization $\theta_j^{\mathrm{cal}}$, we compute
$S_j=S(\theta_j^{\mathrm{cal}})$. Let $S_{(m)}$ denote the $m$-th
smallest of these scores, with the convention $S_{(N+1)}=\infty$.
We consider two calibration rules that use the same scores to determine how many beam pairs to retain. The choice of rule depends on whether the goal is marginal or PAC coverage.

\subsection{Calibrating the Subset Size}

\paragraph{Marginal calibration rule.}
For a target miss probability $\delta\in(0,1)$, we use the standard
split-conformal quantile~\cite{angelopoulos2023gentle},
\begin{equation}\label{eq:m}
m=\left\lceil(N+1)(1-\delta)\right\rceil,
\qquad
\widehat L=S_{(m)}.
\end{equation}
For example, with $N=300$ calibration realizations and a target
coverage of 95\%, we have $m=286$. If the 286th smallest calibration
score is 58, we retain the first 58 beam pairs. 

This rule controls the probability of exceeding the gain tolerance
jointly over the $N$ calibration samples and a new channel realization.

\paragraph{PAC calibration rule.}
In addition to the target coverage $1-\delta$, we specify a confidence
level $1-\gamma$, where $\gamma\in(0,1)$. We want the selected subset
to contain an $\epsilon$-near-optimal beam pair on at least a fraction
$1-\delta$ of future channel realizations. PAC calibration ensures that
this requirement holds with probability at least $1-\gamma$ over the
draw of the calibration sample.

To obtain this PAC guarantee, we choose the rank $m_\gamma$ using the binomial criterion of Vovk~\cite{vovk2012conditional}. A related approach to calibrating prediction sets appears in Park et al.~\cite{park2020pac}.
For a binomial random variable $X\sim\operatorname{Bin}(N,1-\delta)$, set
\begin{equation}\label{eq:mgamma}
\begin{aligned}
m_\gamma &=\min\bigl\{m\in\{1,\ldots,N\}:\Pr(X\geq m)\leq\gamma\bigr\},\\
\widehat L &= S_{(m_\gamma)}.
\end{aligned}
\end{equation}
If no rank satisfies the criterion, we set $m_\gamma=N+1$.
To understand the choice of $m_\gamma$, consider a subset
whose true coverage is exactly $1-\delta$. Among $N$ independent
calibration realizations, the number covered by this subset follows
a binomial distribution with parameters $N$ and $1-\delta$.
We choose $m_\gamma$ so that the probability of covering at least
$m_\gamma$ realizations is at most $\gamma$ under this distribution.

For either rule, the output is the set of the first $\widehat L$
ranked pairs when $\widehat L$ is finite, and the full codebook $\mathcal B$ when $\widehat L=\infty$. This procedure is summarized in Alg.~\ref{alg:crs}.

\begin{algorithm}[htbp]
\caption{Conformal representative subset (CRS) for beam training}
\label{alg:crs}
\begin{algorithmic}[1]
\Require Full codebook $\mathcal B$, training set
    $\mathcal D_{\mathrm{tr}}$, calibration set
    $\mathcal D_{\mathrm{cal}}$ of size $N$,
    gain tolerance $\epsilon$, target miss probability $\delta$,
    and calibration rule (with confidence $1-\gamma$ for PAC calibration).
\Ensure Learned beam-pair subset $\widehat{\mathcal A}\subseteq\mathcal B$.

\State Using $\mathcal D_{\mathrm{tr}}$, construct a ranked list
    $b_1,\ldots,b_M$ of distinct beam pairs from $\mathcal B$.

\State Compute the score of each realization in
    $\mathcal D_{\mathrm{cal}}$ using \eqref{eq:beam-hit-rank}.

\If{marginal calibration}
    \State Set $\widehat L\gets S_{(m)}$ using \eqref{eq:m}.
\Else
    \State Set $\widehat L\gets S_{(m_\gamma)}$ using \eqref{eq:mgamma}.
\EndIf

\If{$\widehat L=\infty$}
    \State Set $\widehat{\mathcal A}\gets\mathcal B$.
\Else
    \State Set $\widehat{\mathcal A}
        \gets\{b_1,\ldots,b_{\widehat L}\}$.
\EndIf

\State \Return $\widehat{\mathcal A}$.
\end{algorithmic}
\end{algorithm}

\subsection{Offline Requirements and Online Probing}

\begin{remark}[Gain information required for calibration scores]
Computing the calibration score requires the optimal gain
over the full codebook and the gains of the ranked beam pairs.
Both can be obtained through offline exhaustive search or
channel simulation.
\end{remark}

\begin{remark}[Computational complexity of calibration]
Given the beam-pair gains, computing the exhaustive-search optimum for each calibration realization takes $O(|\mathcal B|)$ time, and finding the first $\epsilon$-near-optimal pair in the ranking takes at most $O(M)$ time. Both marginal and PAC calibration use the same scores and differ only in the choice of
the order statistic, whose index depends solely on the prescribed parameters and $N$ and can be computed in advance. The required order statistic can be obtained in $O(N)$ time using a linear-time selection algorithm.
Since $M\leq|\mathcal B|$, the calibration complexity is $O(N|\mathcal B|)$.
\end{remark}

Once the subset is learned, we probe the
same subset on each new channel realization. 
In \cref{sec:coverage}, we establish finite-sample coverage guarantees for $\widehat{\mathcal A}$ under both marginal and PAC calibration.
If the beamforming gains $G_\theta(b)$ used for calibration are observed with noise, \cref{prop:robust} gives the corresponding coverage guarantee.
Compared with exhaustive search, the number of probes per realization is reduced from $|\mathcal B|$ to $|\widehat{\mathcal A}|$.
To quantify this reduction, we derive bounds on $\widehat{L}$ in \cref{sec:cardinality}.

\section{Coverage Guarantees and Subset Size}\label{sec:theory}

This section addresses two questions. First, under what conditions does
the set returned by Alg.~\ref{alg:crs} contain an $\epsilon$-near-optimal beam pair with probability at least $1-\delta$ on a new channel realization? Second, how many beam pairs does the algorithm retain?
Proofs of the results are given in Appendix~\ref{app:proofs}.

\subsection{Marginal and PAC Coverage Guarantees}
\label{sec:coverage}

To distinguish the two coverage guarantees provided by
Alg.~\ref{alg:crs}, recall that, even with the ranking fixed, different calibration
sets $\mathcal D_{\mathrm{cal}}$ can yield different subsets
$\widehat{\mathcal A}$. Consequently,
$\operatorname{Cov}(\widehat{\mathcal A})$ is itself a random
variable. The two calibration rules differ in how they control
this random variable.
Throughout this subsection, we condition on the training channel
realizations $\mathcal D_{\mathrm{tr}}$ and fix any beam-pair
ranking constructed from these data, including any of the rankings
in \cref{sec:orderings}.

\emph{Marginal calibration} ensures that the learned subset
meets the coverage target on average over possible calibration
sets. In particular, when the calibration and new channel
realizations are drawn independently from $\mathcal P$,
independently of the training data, we have
\begin{equation}\label{eq:marginal-coverage}
\mathbb E_{\mathcal D_{\mathrm{cal}}\sim\mathcal{P}^N}\!\left[
  \operatorname{Cov}(\widehat{\mathcal A})
  \,\middle|\, \mathcal D_{\mathrm{tr}}
\right]
\geq 1-\delta .
\end{equation}

The following theorem establishes a more general marginal
coverage guarantee under exchangeability, a weaker assumption
than independent and identically distributed (i.i.d.) sampling.
Exchangeability allows dependence among channel realizations,
provided that their joint distribution remains unchanged under
any permutation~\cite{aldous1985exchangeability,vovk2005algorithmic}.

\begin{theorem}[Marginal coverage]\label{thm:validity}
Suppose the calibration realizations $\mathcal D_{\mathrm{cal}}$ and a new channel
realization $\theta$ are exchangeable conditionally on
$\mathcal D_{\mathrm{tr}}$.
Let $\widehat{\mathcal A}$ be the subset returned by
Alg.~\ref{alg:crs} using the marginal calibration rule
in \eqref{eq:m}. Then
\begin{equation}\label{eq:marginal-joint}
\Pr\!
\left\{\widehat{\mathcal A}\cap N_\epsilon(\theta)\neq\varnothing
\,\middle|\, \mathcal D_{\mathrm{tr}}
\right\}
\geq 1-\delta .
\end{equation}
\end{theorem}
When $\theta$ is drawn from $\mathcal P$ independently of the
training and calibration data, the left-hand side of
\eqref{eq:marginal-joint} equals the expected coverage of
$\widehat{\mathcal A}$ over calibration sets, yielding
\eqref{eq:marginal-coverage}.

Although marginal calibration meets the coverage target on
average, a particular calibration set may still yield a subset
with coverage below $1-\delta$.
When we calibrate once and reuse the learned subset across many
future channel realizations, we may wish to limit the probability
of obtaining such a subset.

\emph{PAC calibration} addresses this concern by ensuring that
the learned subset meets the coverage target with probability
at least $1-\gamma$ over calibration sets.
The following theorem establishes this guarantee under i.i.d.\
sampling.

\begin{theorem}[PAC coverage]\label{thm:pac}
Suppose the $N$ calibration realizations are drawn independently
from $\mathcal P$ and independently of $\mathcal D_{\mathrm{tr}}$.
Let $\widehat{\mathcal A}$ be the subset returned by
Alg.~\ref{alg:crs} using the PAC calibration rule
in \eqref{eq:mgamma} with confidence level $1-\gamma$. Then
\begin{equation}\label{eq:pac-coverage}
\Pr_{\mathcal D_{\mathrm{cal}}\sim\mathcal{P}^N}\!\left\{
  \operatorname{Cov}(\widehat{\mathcal A})\geq 1-\delta
  \,\middle|\, \mathcal D_{\mathrm{tr}}
\right\}
\geq 1-\gamma.
\end{equation}
\end{theorem}

In \eqref{eq:pac-coverage}, $1-\delta$ specifies the required
coverage of the subset used at deployment, while $\gamma$ bounds
the probability that calibration yields a subset whose coverage
falls below this target.
This type of guarantee is also known as training-conditional
coverage in the conformal prediction
literature~\cite{vovk2012conditional}.

Both \cref{thm:validity} and \cref{thm:pac} apply to any
beam-pair ranking constructed from $\mathcal D_{\mathrm{tr}}$,
even when the beamforming gains used to construct the ranking
are approximate.

\subsection{How many beam pairs does marginal calibration retain?}
\label{sec:cardinality}

For a fixed beam-pair ranking, if the channel distribution were
known, we could evaluate the coverage of the first $\ell$ ranked
beam pairs for every $\ell$ and determine the shortest prefix
that meets the coverage target. We refer to its length as the
\emph{oracle prefix length}. In practice, the channel distribution
is unknown, and marginal calibration determines how many beam
pairs to retain from a finite sample of calibration realizations.
We now quantify how close the calibrated subset size is to
the oracle prefix length.

For $\ell=1,\ldots,M$, let
\begin{equation}\label{eq:prefix-coverage}
C(\ell)=\operatorname{Cov}(\{b_1,\ldots,b_\ell\}),
\qquad \ell=1,\ldots,M,
\end{equation}
and set $C(\infty)=1$ to account for the full-codebook fallback, and $C(0)=0$.
For a target miss probability $q\in(0,1)$, define the oracle
prefix length as
\begin{equation}\label{eq:oracle-length}
\ell^\star(q)
:=\min\bigl\{\ell\in\{1,\ldots,M,\infty\}:C(\ell)\geq 1-q\bigr\}.
\end{equation}
In particular, $\ell^\star(\delta)$ is the oracle benchmark
for the coverage target in \eqref{eq:intro-beam-subset}
under the given ranking.

\begin{theorem}[Prefix length under marginal calibration]
\label{thm:size}
Suppose the calibration realizations are drawn independently from $\mathcal P$ and independently of $\mathcal D_{\mathrm{tr}}$.
For any beam-pair ranking constructed from $\mathcal D_{\mathrm{tr}}$,
the prefix length $\widehat L$ selected by the marginal calibration
rule in \eqref{eq:m} satisfies, for every $\eta>0$,
\begin{equation}\label{eq:prefix-length-bound}
\begin{aligned}
&\Pr_{\mathcal D_{\mathrm{cal}}\sim\mathcal{P}^N}\!\left\{
  \ell^\star(\delta+\eta)
  \leq \widehat L
  \leq \ell^\star\!\left(\delta-\eta-\tfrac{2}{N}\right)
  \,\middle|\,\mathcal D_{\mathrm{tr}}
\right\}
\\[-1pt]&\qquad\geq 1-2e^{-2N\eta^2},
\end{aligned}
\end{equation}
where we adopt the conventions $\ell^\star(q)=\infty$ for
$q\leq0$ and $\ell^\star(q)=0$ for $q\geq1$.
\end{theorem}

The upper bound in \cref{thm:size} shows that, with high
probability, marginal calibration retains no more beam pairs
than an oracle would require under the same ranking to achieve
a higher coverage target of $1-\delta+\eta+2/N$.
Thus, if a slightly higher coverage target requires only a few additional beam pairs, marginal calibration incurs little additional probing overhead relative to the oracle prefix.

\section{Ranking Candidate Beam Pairs}
\label{sec:orderings}

The coverage guarantees in the previous section hold for any beam-pair ranking. However, a good ranking can further reduce
the probing overhead by placing a small number of beam pairs that collectively cover a large fraction of channel realizations at the top of the list.
In this section, we introduce three ranking rules and establish a
performance guarantee for the greedy $\epsilon$-coverage ranking.

\subsection{Ranking Methods}

Recall that we construct a ranked list of $M$ distinct beam pairs $b_1,\ldots,b_M$ from the full codebook $\mathcal B$. 
Suppose that a probing budget $K$ is imposed, i.e., the learned subset must satisfy $|\widehat{\mathcal A}|\leq K$. 
Obviously, we require $K\le M \le|\mathcal B|$.

Table~\ref{tab:beam-pair-rankings} summarizes the three ranking rules, their training information requirements.
Arrival ranking is motivated by the representative action
selection algorithm in~\cite{zhou2025representative}, while
frequency ranking is a budget-aware variant. For any probing
budget $K$, frequency ranking maximizes the fraction of
training realizations for which the first $K$ pairs contain
the designated optimal pair.
Remarkably, despite requiring substantially less information,
frequency ranking achieves empirical coverage comparable to
that of greedy ranking in our DeepMIMO experiments
(Section~\ref{sec:experiments}).
However, rarely optimal pairs may
cover many realizations, and frequently optimal pairs may
have substantial overlap in coverage. These observations
motivate the greedy ranking below.

\begin{table}[htbp]
\centering
\caption{Comparison of beam-pair ranking rules. Computational
complexity refers to constructing the complete ranking given
the required training information.}
\label{tab:beam-pair-rankings}
\small
\renewcommand{\arraystretch}{1.3}
\setlength{\tabcolsep}{4pt}
\begin{tabular}{@{}p{0.17\textwidth}
                   p{0.22\textwidth}
                   p{0.30\textwidth}
                   p{0.24\textwidth}@{}}
\hline
\textbf{Ranking}
& \textbf{Training information}
& \textbf{Descriptions}
& \textbf{Time complexity} \\
\hline

Arrival
& An optimal pair for each realization
& Rank distinct optimal pairs in order of first appearance.
& $O(|\mathcal D_{\mathrm{tr}}|)$ \\

Frequency
& An optimal pair for each realization
& Rank pairs by decreasing frequency of optimality.
& $O(|\mathcal D_{\mathrm{tr}}|+M\log M)$ \\

Greedy $\epsilon$-coverage
& $\epsilon$-near-optimal pairs for each realization
& Select the pair that covers the largest number of previously
  uncovered realizations at each step.
& $O((|\mathcal D_{\mathrm{tr}}|+M)|\mathcal B|)$ \\

\hline
\end{tabular}
\end{table}

\subsection{Coverage Guarantee for Greedy Ranking}

The greedy ranking first selects the beam pair that covers the
largest number of training realizations. At each subsequent step,
it selects the beam pair that covers the largest number of
training realizations left uncovered by the previously selected
pairs. Ties are broken arbitrarily.
Alg.~\ref{alg:greedy} summarizes this procedure.

\begin{algorithm}[htbp]
\caption{Greedy $\epsilon$-coverage ranking}
\label{alg:greedy}
\begin{algorithmic}[1]
\Require Training realizations $\mathcal D_{\mathrm{tr}}$,
         full codebook $\mathcal B$, gain tolerance $\epsilon>0$,
         ranking length $M\leq|\mathcal B|$
\Ensure Ranked list $(b_1,\ldots,b_M)$
\State $U\gets\mathcal D_{\mathrm{tr}}$
       \Comment{Set of uncovered training realizations}
\For{$k=1,\ldots,M$}
    \State Select an unranked pair $b_k\in\mathcal B$ maximizing
    $\#\{\theta\in U:b_k\in N_\epsilon(\theta)\}$.
    \State $U\gets\{\theta\in U:b_k\notin N_\epsilon(\theta)\}$
\EndFor
\State \Return $(b_1,\ldots,b_M)$
\end{algorithmic}
\end{algorithm}

We now quantify how well the greedy ranking performs on future
channel realizations. For a probing budget $K$, define the best
coverage attainable by probing at most $K$ beam pairs as
\[
\mathrm{OPT}_K
:=
\max_{\cA\subseteq\mathcal B,\;|\cA|\leq K}
\operatorname{Cov}(\cA).
\]
This benchmark allows the optimal subset to be chosen separately for each probing budget. 
Note that the optimal value of~\eqref{eq:intro-beam-subset} is the smallest
$K$ for which $\mathrm{OPT}_K\geq 1-\delta$.
The following theorem shows that a single greedy ranking achieves a constant-factor approximation to the optimal
coverage for every probing budget, up to a finite-sample error.

\begin{theorem}[Coverage guarantee for greedy ranking]
\label{thm:greedy}
Suppose that the training channel realizations in
$\mathcal D_{\mathrm{tr}}$ are drawn independently from
$\mathcal P$. Let $\cA_K^{\mathrm{greedy}}=\{b_1,\ldots,b_K\}$
denote the first $K$ beam pairs returned by
Alg.~\ref{alg:greedy}.

For any $\rho\in(0,1)$, with probability at least $1-\rho$
over $\mathcal D_{\mathrm{tr}}$, simultaneously for all
$K=1,\ldots,M$,
\[
\operatorname{Cov}(\cA_K^{\mathrm{greedy}})
\geq
\left(1-\frac{1}{e}\right)\mathrm{OPT}_K
-2\tau_K,
\]
where $e$ is Euler's number, and
\[
\tau_K
:=
\sqrt{
\frac{K\log|\mathcal B|+\log(4K^2/\rho)}
     {2|\mathcal D_{\mathrm{tr}}|}
}.
\]
\end{theorem}
\Cref{thm:greedy} shows that, for any probing budget $K\leq M$,
the first $K$ pairs in the greedy ranking achieve at least a
$1-1/e$ fraction of the best coverage attainable by any $K$
pairs in the full codebook, up to a finite-sample error.
The approximation factor $1-1/e$ is optimal in the worst case
for polynomial-time algorithms for general maximum coverage
unless $\mathrm{P}=\mathrm{NP}$ \cite{feige1998threshold}.
The additive error decreases as the number of training
realizations increases and depends only logarithmically on the codebook size.

Importantly, the guarantee holds simultaneously for all valid probing
budgets. It therefore also applies to the finite $\widehat L$ selected by calibration in Alg.~\ref{alg:crs}. In particular, if the ranked list is generated via Alg.~\ref{alg:greedy}, the learned subset $\widehat{\cA}$ satisfies
\[
\operatorname{Cov}(\widehat{\cA})
\geq
\left(1-\frac{1}{e}\right)
\mathrm{OPT}_{\widehat L}
-2\tau_{\widehat L}.
\]
Thus, \cref{thm:greedy} complements the coverage guarantees
in \cref{thm:validity,thm:pac} by quantifying how well the
learned subset performs relative to the best subset of the
same size in the full codebook.

\subsection{Computational Complexity}

The computational costs in Table~\ref{tab:beam-pair-rankings}
assume that the required training information is available.

Arrival ranking requires a single pass over the training
realizations, using a hash set to record previously encountered
optimal pairs. Frequency ranking additionally requires sorting
the distinct optimal pairs by their frequencies of optimality.

For greedy ranking, we maintain, for each beam pair, the
number of uncovered training realizations for which it is
$\epsilon$-near-optimal. Initializing these counts takes
$O(|\mathcal D_{\mathrm{tr}}||\mathcal B|)$ time.
At each step, selecting the beam pair with the largest count
takes $O(|\mathcal B|)$ time. For each newly covered
realization, we decrement the counts of all its
$\epsilon$-near-optimal beam pairs. Since each realization
is covered for the first time at most once, the total cost
of these updates over all $M$ steps is
$O(|\mathcal D_{\mathrm{tr}}||\mathcal B|)$.
Thus, greedy ranking can be implemented in
$O((|\mathcal D_{\mathrm{tr}}|+M)|\mathcal B|)$ time
and $O(|\mathcal D_{\mathrm{tr}}||\mathcal B|)$ space.

Both ranking and calibration are performed offline.
For each new channel realization, the transmitter and receiver probe the $\widehat L$ beam pairs in the learned subset.

\section{Extensions}\label{sec:extensions}

\paragraph{Calibration with estimated gains.}
In practice, calibration scores may be computed using
estimated beamforming gains $\widehat G_\theta(b)$ obtained
from simulations or noisy measurements.

\begin{proposition}[Robust calibration]\label{prop:robust}
Suppose that the calibration and test channel realizations, together with their gain estimates, are exchangeable conditionally on \(\mathcal D_{\mathrm{tr}}\) and that
\[
\Pr\!\left\{
\max_{b\in\mathcal B}
|\widehat G_\theta(b)-G_\theta(b)|
\leq\eta/2
\right\}\geq1-\beta.
\]
Apply marginal calibration in Alg.~\ref{alg:crs}
using $\widehat G_\theta$ in place of $G_\theta$ and
tolerance $\epsilon-\eta$, where $0\leq\eta\leq\epsilon$.
Then
\[
\Pr\!\left\{
\widehat{\mathcal A}\cap N_\epsilon(\theta)\neq\varnothing
\right\}\geq1-\delta-\beta.
\]
\end{proposition}

Errors in the gains used for \emph{training} do not affect
the coverage guarantees, since these hold for any beam-pair
ranking constructed from $\mathcal D_{\mathrm{tr}}$.
They may, however, affect the size of the learned subset.

\paragraph{Distribution shift.}
If channel realizations during deployment follow a different
distribution $\mathcal P'$ with a known and bounded likelihood
ratio $w=\mathrm d\mathcal P'/\mathrm d\mathcal P$, weighted
conformal prediction~\cite{tibshirani2019conformal} applies
directly to the calibration scores. We assign weight
$w(\theta_j^{\mathrm{cal}})$ to each score $S_j$ and weight
$w_{\max}:=\sup_\theta w(\theta)$ to $+\infty$, and take
the weighted $(1-\delta)$-quantile.

\begin{proposition}[Coverage under distribution shift]
\label{prop:weighted}
Let
\(
p_j:=
\frac{w(\theta_j^{\mathrm{cal}})}
{\sum_{i=1}^N w(\theta_i^{\mathrm{cal}})+w_{\max}}.
\)
Replace the marginal calibration rule in
Alg.~\ref{alg:crs} with
\(
\widehat L
:=\min\left\{\ell\in\{1,\ldots,M\}:
\sum_{j:S_j\leq\ell}p_j\geq1-\delta
\right\},
\)
with $\min\varnothing=\infty$.
If the calibration realizations are drawn i.i.d.\ from
$\mathcal P$ and $\theta\sim\mathcal P'$ independently,
then the learned subset $\widehat{\mathcal A}$ satisfies
\[
\Pr\!\left\{
\widehat{\mathcal A}\cap N_\epsilon(\theta)\neq\varnothing
\right\}\geq1-\delta.
\]
\end{proposition}

When the ratio is unknown, adaptive conformal inference~\cite{gibbs2021adaptive} can update $\delta$ online whenever coverage feedback is available, for example, through periodic exhaustive search.

\section{DeepMIMO Beam-Pair Training}\label{sec:experiments}

We evaluate Alg.~\ref{alg:crs}, hereafter referred to as CRS method, for reducing beam training overhead while meeting a prescribed coverage target.

We measure online beam training overhead by the number of
beam-pair probes per user. For CRS, this number equals the
subset size $|\widehat{\mathcal A}|$, since every user probes
all beam pairs in the learned subset. Throughout the experiments,
we assume that each probe, including those used for coarse beam
training, consumes one pilot. Thus, the number of probes per
user also equals the number of transmitted pilots per user.

We first compare CRS with alternative beam training methods
under noiseless measurements. We then examine how the gain
tolerance, target coverage, and calibration rule affect the size
and empirical coverage of the learned subset.
Finally, we investigate the effect of noisy online measurements
on beam selection.

\subsection{Experimental Setup}

\begin{figure}[htbp]
\centering
\includegraphics[width=0.85\linewidth]{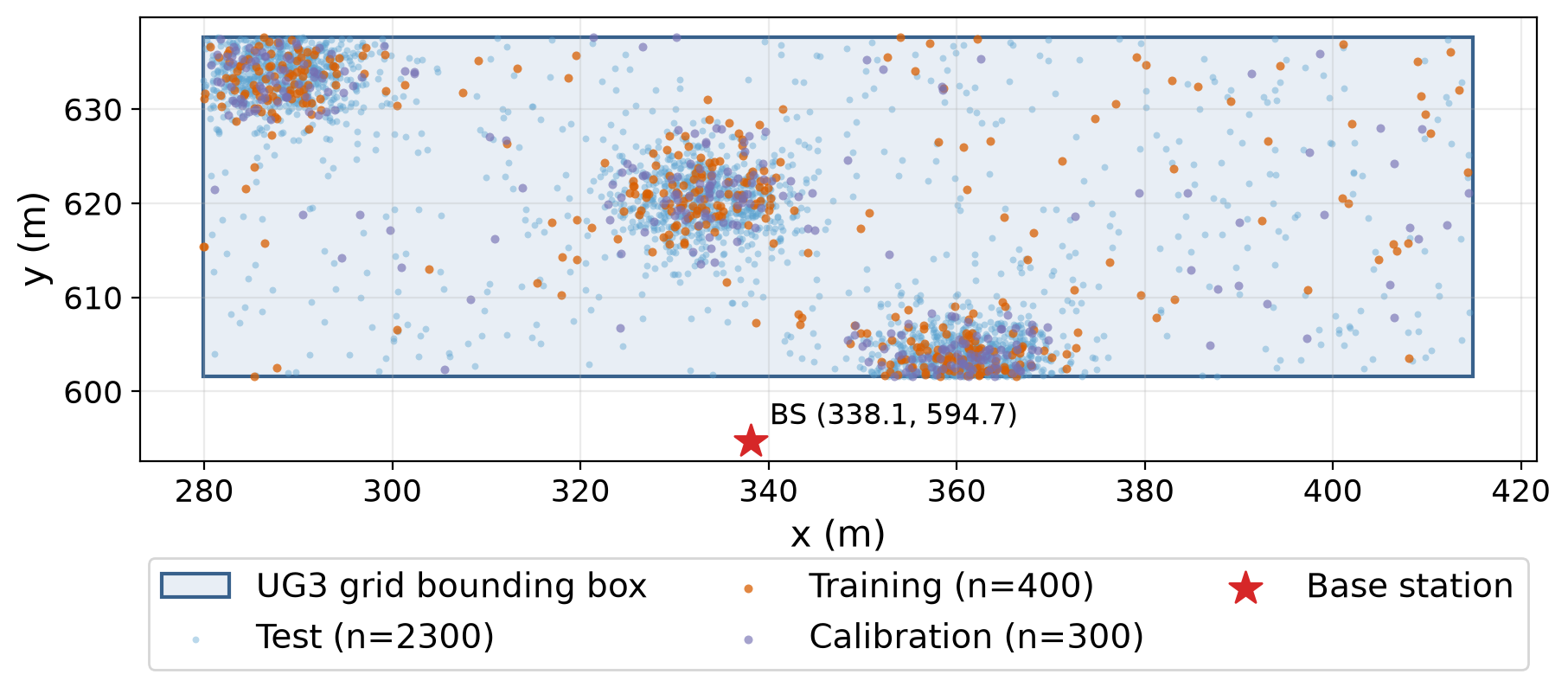}
\caption{User locations on the DeepMIMO UG3 grid. The rectangle bounds the grid
and the star marks the BS. The colors distinguish the 400 training,
300 calibration, and 2,300 test locations. The three dense regions
correspond to the Gaussian hotspots.}
\label{fig:users}
\end{figure}

We generate downlink channels at 28~GHz using the DeepMIMO
\texttt{O1\_28} scenario~\cite{deepmimo}. We use a single BS
(transmitter set 16, index 0) and sample user equipment (UE)
locations from the UG3 grid with at least one propagation path.
As shown in Fig.~\ref{fig:users}, the service area contains three
hotspots at different azimuths relative to the BS. We assign 80\%
of the sampling weight equally to three Gaussian components and
20\% to a uniform background. The hotspot centers, in meters, are
$(361.1,601.62)$, $(333.6,620.62)$, and $(287.5,634.12)$.
Each component has standard deviations of 5 and 3~m along the
$x$ and $y$ axes, respectively. For each UE, we draw a yaw offset
uniformly from $\{-180^\circ,-150^\circ,\ldots,150^\circ\}$.

The BS and UE employ $8\times16$ and $4\times8$ uniform planar
arrays, respectively, with half-wavelength element spacing.
At each end, we form a discrete Fourier transform (DFT) codebook
from Kronecker products of the one-dimensional DFT vectors along
the two array dimensions. The 128 transmit beams and 32 receive
beams yield $|\mathcal B|=4{,}096$ candidate pairs.

We sample 3,000 distinct user locations without replacement,
allocating 400 to training, 300 to calibration, and 2,300 to
testing. 
Fig.~\ref{fig:pair-frequency} summarizes all 3,000 users,
whereas CRS learns the beam-pair ranking from the 400 training users.
Unless otherwise specified, we use this data split
throughout the experiments.

\paragraph{Performance measures}
For a channel realization $\theta$ with channel matrix
$\mathbf H_\theta$, the linear beamforming gain of a beam pair
$b=(\mathbf f,\mathbf w)$ is
$g_\theta(b)=|\mathbf w^{\mathrm H}\mathbf H_\theta\mathbf f|^2$.
The corresponding gain in dB is
$G_\theta(b)=10\log_{10}g_\theta(b)$.
Let $\widehat b_\theta$
denote the beam pair selected by the beam training method.
We measure its \textit{gain loss} relative to exhaustive DFT alignment as
\begin{equation}\label{eq:beam-gain-loss}
\Delta_\theta
= \max_{b\in\mathcal B} G_\theta(b)
- G_\theta(\widehat b_\theta)
\quad\text{(dB)}.
\end{equation}

We define the empirical \textit{success rate} as the fraction of test channel realizations for which $\Delta_\theta\leq\epsilon$, with $\epsilon=1$~dB unless otherwise specified.
When beam gains are measured without noise, selecting the pair
with the highest gain in the learned subset succeeds whenever
the subset contains an $\epsilon$-near-optimal pair. Hence, the
empirical success rate equals the \textit{empirical coverage} of the
learned subset. With noisy measurements, the selected pair may
fail to be $\epsilon$-near-optimal even when the subset contains
such a pair.

Each beam-pair measurement, whether coarse or fine,
requires one pilot.

\subsection{Coverage at Matched Probing Budgets}

\emph{CRS.}
We evaluate Alg.~\ref{alg:crs} with two rankings from
Table~\ref{tab:beam-pair-rankings}. We refer to the variant
using the greedy $\epsilon$-coverage ranking
(Alg.~\ref{alg:greedy}) as Greedy CRS and the variant
using the frequency ranking as Frequency CRS.
For each target coverage level, we apply marginal calibration
separately to each ranking using the same calibration set
$\mathcal D_{\mathrm{cal}}$.
Each variant probes its learned
subset for every test user and selects the pair with the
highest measured gain.

For the following baselines, we pool the 400 training and 300
calibration users for offline learning. 
At each target coverage level, we set the baseline pilot budget
to $K=|\widehat{\mathcal A}|$, where $\widehat{\mathcal A}$ is
the subset returned by Greedy CRS.
Frequency CRS retains its own calibrated size.

\emph{Top-$K$ mean gain.} We rank DFT pairs by their average
linear power gain over the 700 offline users and probe the first
$K$ pairs for every new user.

\emph{Hierarchical search.} 
Each end uses a $2\times2$ subarray
for coarse sweeping. The 16 coarse beam pairs correspond to
disjoint branches of the fine DFT codebook. After probing all
16 coarse pairs, the single-branch method spends the remaining
$K-16$ pilots on fine pairs in the strongest branch. The two-branch
method splits these pilots evenly between the two strongest
branches, assigning any extra pilot to the stronger branch.
Both methods use the offline users to select fine pairs within
each branch.

\emph{Digital-twin-assisted codebook learning.} We adapt the
approach of \cite{luo2026digital} to joint transmit--receive beam
training. We use DeepMIMO channels for both offline learning and
online evaluation at separate locations, with no additional
twin mismatch. We cluster the offline users into $K$ groups
using measurements from 128 sensing pairs. For each cluster,
we initialize a deep deterministic policy gradient (DDPG) agent
with the DFT pair that maximizes the cluster mean gain. We train
for 1,000 steps with 4-bit phase control and retain the initial
pair as a fallback candidate. We learn a separate codebook for
each $K$. Each new user probes the $K$ resulting pairs. The
128 sensing measurements are used only offline.

The DDPG codebook can contain pairs outside $\mathcal B$. We use
the same DFT reference in~\eqref{eq:beam-gain-loss} throughout,
so a learned pair can in principle have negative loss.

\begin{figure}[htbp]
\centering
\includegraphics[width=0.85\linewidth]{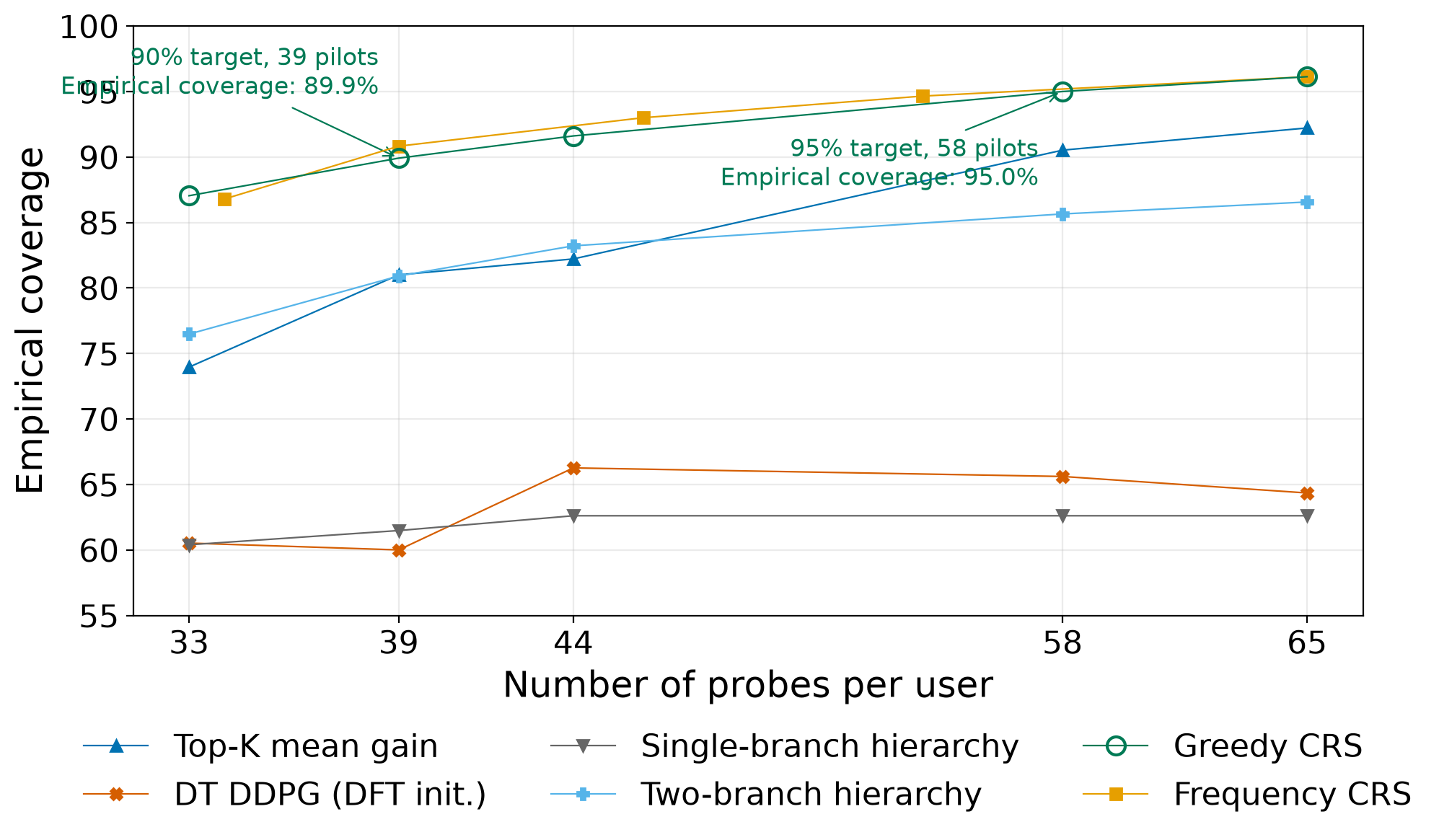}
\caption{Percentage of the 2,300 test users for whom the selected
beam pair is $1$-dB-near-optimal under noiseless measurements, versus the number of online pilots per user.
Greedy CRS and Frequency CRS use different beam-pair rankings and
the same marginal calibration rule. From left to right, {the five
points on each CRS curve correspond to the coverage targets
$1-\delta\in\{0.85,0.90,0.92,0.95,0.97\}$.}
At the 90\%
target, Greedy CRS attains 39 beam pairs and achieves 89.9\%
empirical coverage. At the 95\% target, it attains 58 and
achieves 95.0\% empirical coverage.
The four baselines use the
same pilot budgets as Greedy CRS.
Both hierarchical methods spend 16 pilots per user on coarse
measurements.
}
\label{fig:comparison}
\end{figure}

Fig.~\ref{fig:comparison} shows empirical coverage at
$\epsilon=1$~dB as a function of the number of online pilots per
user. For coverage targets $1-\delta$ of 85\%, 90\%, 92\%, 95\%,
and 97\%, marginal calibration selects 33, 39, 44, 58, and 65
beam pairs for Greedy CRS, respectively. At the 95\% target, the
same 58 pairs cover 2,185 of the 2,300 test users, yielding
95.00\% empirical coverage with 98.6\% fewer pilots per user
than exhaustive alignment over all 4,096 pairs.

At 58 pilots per user, Top-$K$ mean gain achieves 90.52\%
empirical coverage, 4.48 percentage points below Greedy CRS.
This is because a pair can have high mean gain even if it mainly serves users already covered by earlier pairs while greedy ranking prioritizes coverage of additional users. The DDPG baseline achieves 65.61\% empirical
coverage at the same budget. It learns a separate codebook for
each budget $K$, so increasing $K$ need not preserve previously learned pairs.

Both hierarchical methods spend 16 of the 58 pilots on coarse
measurements. Probing fine pairs only in the strongest coarse
branch yields 62.61\% empirical coverage. Splitting the remaining
42 pilots equally between the two strongest branches raises
empirical coverage to 85.65\%. The second branch can provide a
near-optimal pair for users missed by the first. Greedy CRS
devotes all 58 pilots to fine beam pairs.

Frequency CRS achieves empirical coverage close to that of
Greedy CRS. At the 95\% target, Frequency CRS retains 54 pairs
and achieves 94.65\% empirical coverage. At a common budget of
39 pilots, empirical coverage is 90.83\% for Frequency CRS and
89.91\% for Greedy CRS. At 65 pilots, both reach 96.13\%.
These results show that the simpler frequency ranking is
competitive in this scenario. 

Empirical coverage on a given test set can fall below the target. Marginal calibration guarantees coverage on average over
calibration samples and future channel realizations. We next
compare it with PAC calibration, which guarantees, with confidence at least $1-\gamma$ over the calibration sample, that the learned subset meets the target coverage.

\subsection{Coverage Reliability and Subset Size}

We compare how often marginal and PAC calibration meet a prescribed
coverage target across calibration samples and how many online pilots
each rule requires. Both rules use the greedy beam-pair ranking, and
we set $\gamma=0.05$ for PAC calibration throughout.

\paragraph{Frequency of meeting the coverage target}
We fix the greedy ranking learned from the original 400 training users.
For this experiment, we pool the 300 original calibration users and the
first 300 original test users. In each of 1,000 repetitions, we draw
300 users with replacement from this pool and apply both calibration
rules to the same draw. We evaluate every learned subset on the same
2,000 users reserved exclusively for testing. The fixed ranking and
test set isolate the effect of varying the calibration sample.

\begin{figure}[htbp]
\centering
\includegraphics[width=0.65\linewidth,height=0.65\textheight,keepaspectratio]{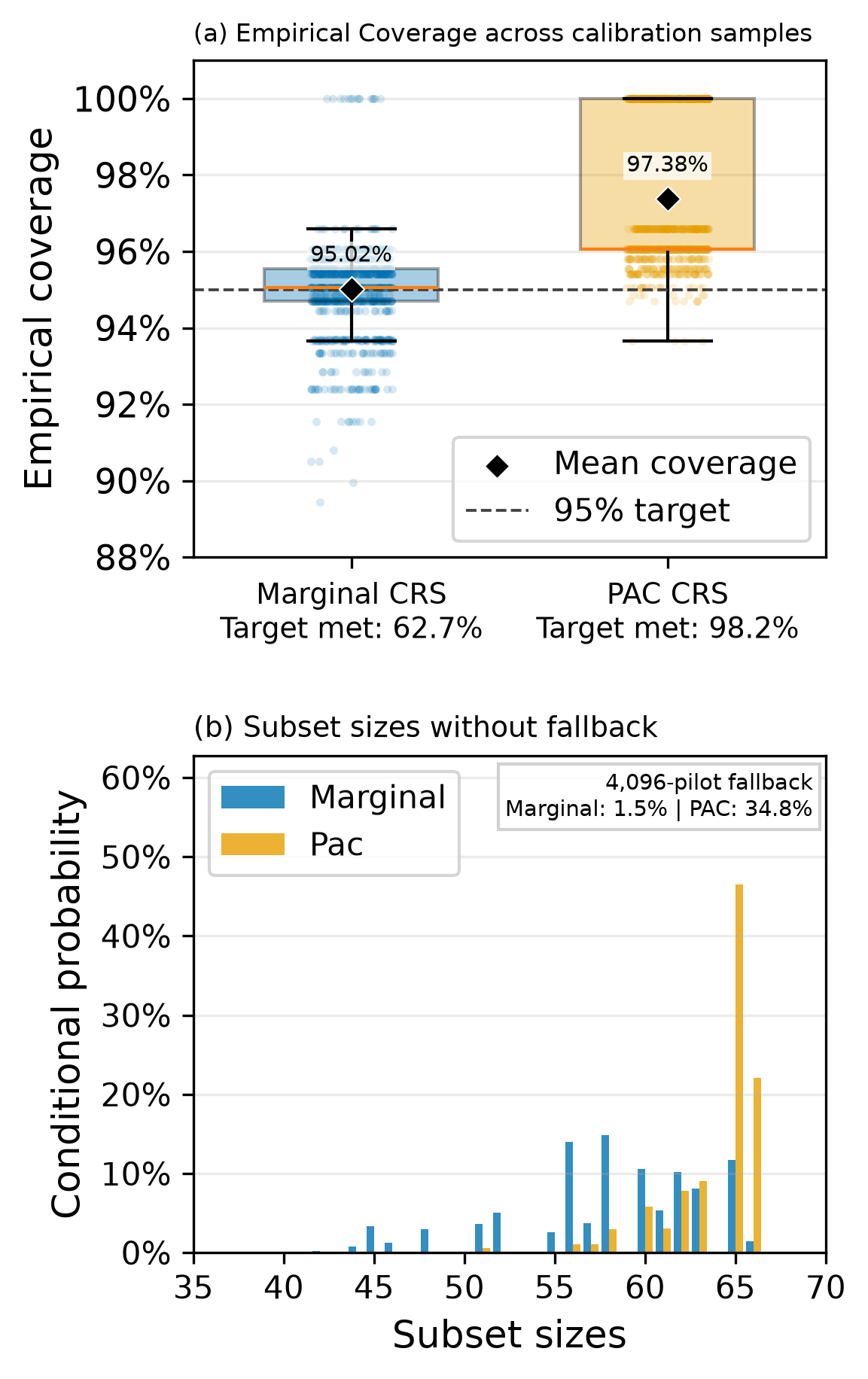}
\caption{Greedy CRS under marginal and PAC calibration over 1,000 paired
bootstrap calibration samples at a 95\% coverage target and a 1~dB gain
tolerance. 
(a) Distribution of empirical coverage on the same 2,000 test users.
Diamonds mark the means, the dashed line marks the target, and the
percentages below the boxes indicate the fraction of repetitions
meeting the target.
(b) Distribution of subset sizes excluding fallback.
Vertical lines mark the medians. The annotation reports
the fallback rate for each calibration rule.
}
\label{fig:bootstrap}
\end{figure}

At a 95\% coverage target and a 1~dB gain tolerance,
Fig.~\ref{fig:bootstrap}(a) shows that marginal calibration achieves
95.02\% mean empirical coverage and meets the target in 62.7\% of
repetitions. PAC calibration achieves 97.38\% mean empirical coverage and
meets the target in 98.2\% of repetitions. 

Thus, PAC calibration met the coverage target more consistently across calibration samples. We next quantify the cost of this higher reliability.

\paragraph{Probing overhead across calibration samples}

As shown in Fig.~\ref{fig:bootstrap}(b), the median subset sizes are 58 and 65 beam pairs for marginal calibration and PAC calibration.
Another difference in overhead comes from full-codebook fallback.
Out of 1,000 repetitions, marginal and PAC calibration fall back
15 (1.5\%) and 348 (34.8\%) times, respectively.

\begin{figure}[htbp]
\centering
\includegraphics[width=0.75\linewidth,height=0.65\textheight,keepaspectratio]{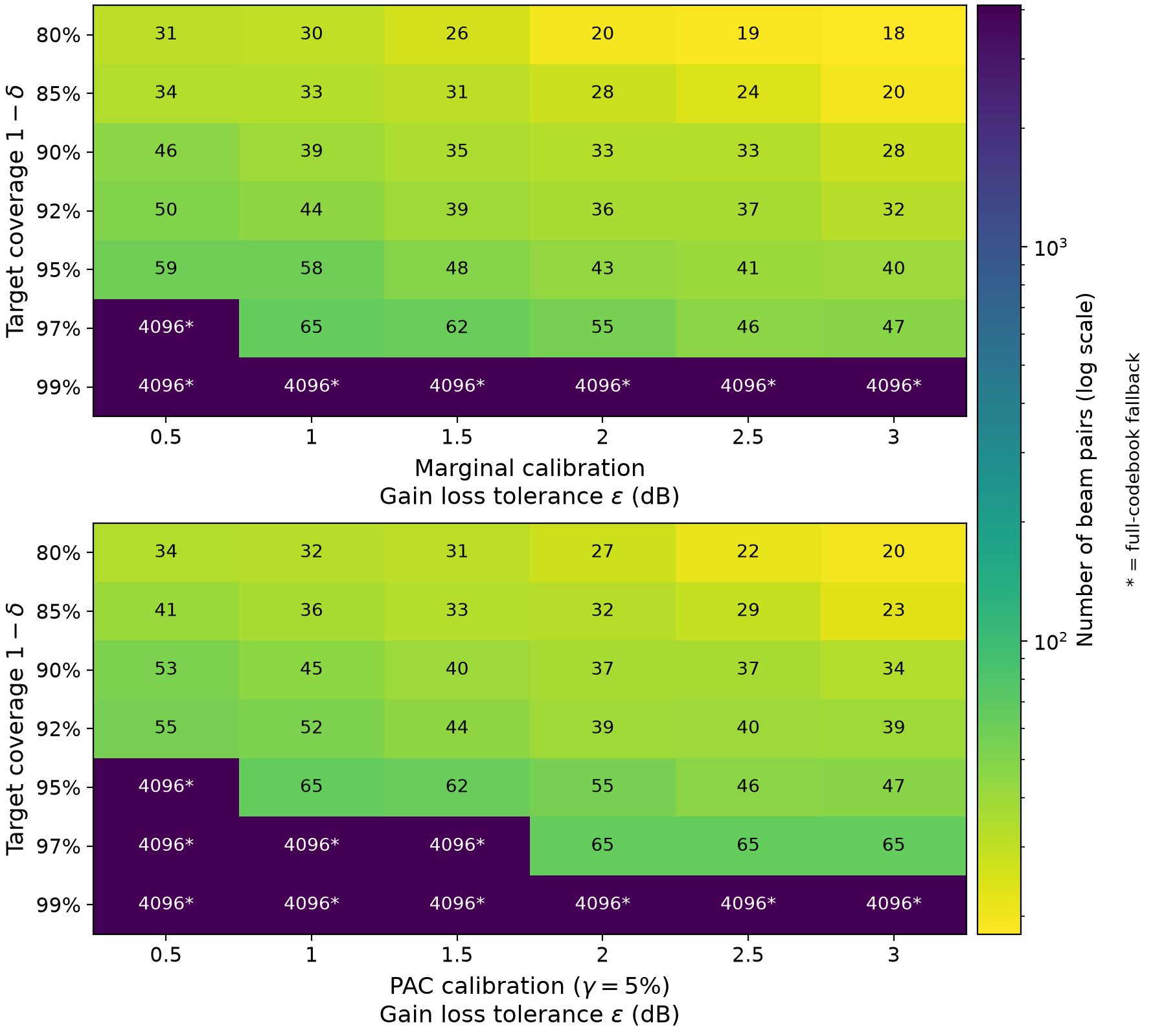}
\caption{Greedy CRS subset size $|\widehat{\mathcal A}|$ on the original
data split under marginal calibration (top) and PAC calibration with
$\gamma=0.05$ (bottom). Rows indicate coverage targets and columns
indicate gain tolerances. Each entry gives the number of retained beam
pairs, which equals the number of online pilots per user. Colors follow
a logarithmic scale. An asterisk indicates fallback to the full codebook
of 4,096 beam pairs.}
\label{fig:sweep}
\end{figure}

\paragraph{Effect of gain tolerance and coverage target}
Fig.~\ref{fig:sweep} reports the subset sizes on the original data
split. For each gain tolerance, we learn a greedy ranking and apply
both rules to the same calibration scores. At a 95\% coverage target
and a 1~dB tolerance, marginal and PAC calibration retain 58 and 65
beam pairs, respectively. Relaxing the tolerance to 2~dB reduces these
sizes to 43 and 55 pairs. At a 97\% coverage target and a 1~dB
tolerance, marginal calibration retains 65 pairs and PAC calibration
returns the full codebook. At a 99\% target, both rules return the
full codebook at every tolerance tested.

Fallback occurs when no prefix of the learned ranking satisfies
the calibration rule at the specified target. If the entire ranking
covers too few users, extending it to include additional near-optimal
pairs can improve coverage. If the entire ranking has sufficient
population coverage but the calibration sample is too small to certify it, increasing the calibration sample size can reduce fallback.

{
\subsection{Beam Selection with Noisy Pilots}

The coverage guarantees established in this paper concern the
probability that the learned subset contains an
$\epsilon$-near-optimal beam pair. Even when such a pair is
present, noisy pilot measurements may prevent its selection.
We now investigate the effect of measurement noise on online
beam selection.

We return to the original data split and fix the two Greedy CRS
subsets obtained by marginal and PAC calibration at
$\epsilon=1$~dB and $1-\delta=95\%$, containing 58 and 65 beam
pairs, respectively. We compare both subsets with exhaustive
sweeping over all 4,096 DFT beam pairs. Offline training and
calibration use noiseless measurements throughout.

\paragraph{Pilot measurement model.}
For each channel realization $\theta$ and probed beam pair
$b=(\mathbf f,\mathbf w)$, let $y_\theta(b)$ denote the
received pilot signal after beamforming. Assuming a unit pilot
symbol, we have
\begin{equation}\label{eq:crs-pilot}
y_\theta(b)
= \mathbf w^{\mathrm H}\mathbf H_\theta\mathbf f
+ z_\theta(b),
\end{equation}
where $z_\theta(b)\sim\mathcal{CN}(0,\sigma^2)$ denotes
additive complex Gaussian noise with variance $\sigma^2$,
independent across beam pairs and trials.
Each method selects the beam pair $\widehat b_\theta$ that
maximizes the measured power $|y_\theta(b)|^2$ among its
probed pairs. We evaluate the true gain loss of the selected
pair using~\eqref{eq:beam-gain-loss}.

We define the reference signal-to-noise ratio (SNR) as
$10\log_{10}(g_{\rm ref}/\sigma^2)$~dB, where $g_{\rm ref}$
is the median exhaustive DFT gain in linear units over the
400 training users. The received SNR therefore varies across
users and beam pairs.
For each of the 2,300 test users and each reference SNR,
we repeat beam selection 100 times with independent noise
realizations. Within each trial, methods probing the same
beam pair share its noise realization. Each method uses one
pilot per probed pair, with equal energy per pilot across
methods.

\begin{figure}[htbp]
\centering
\includegraphics[width=0.85\linewidth]{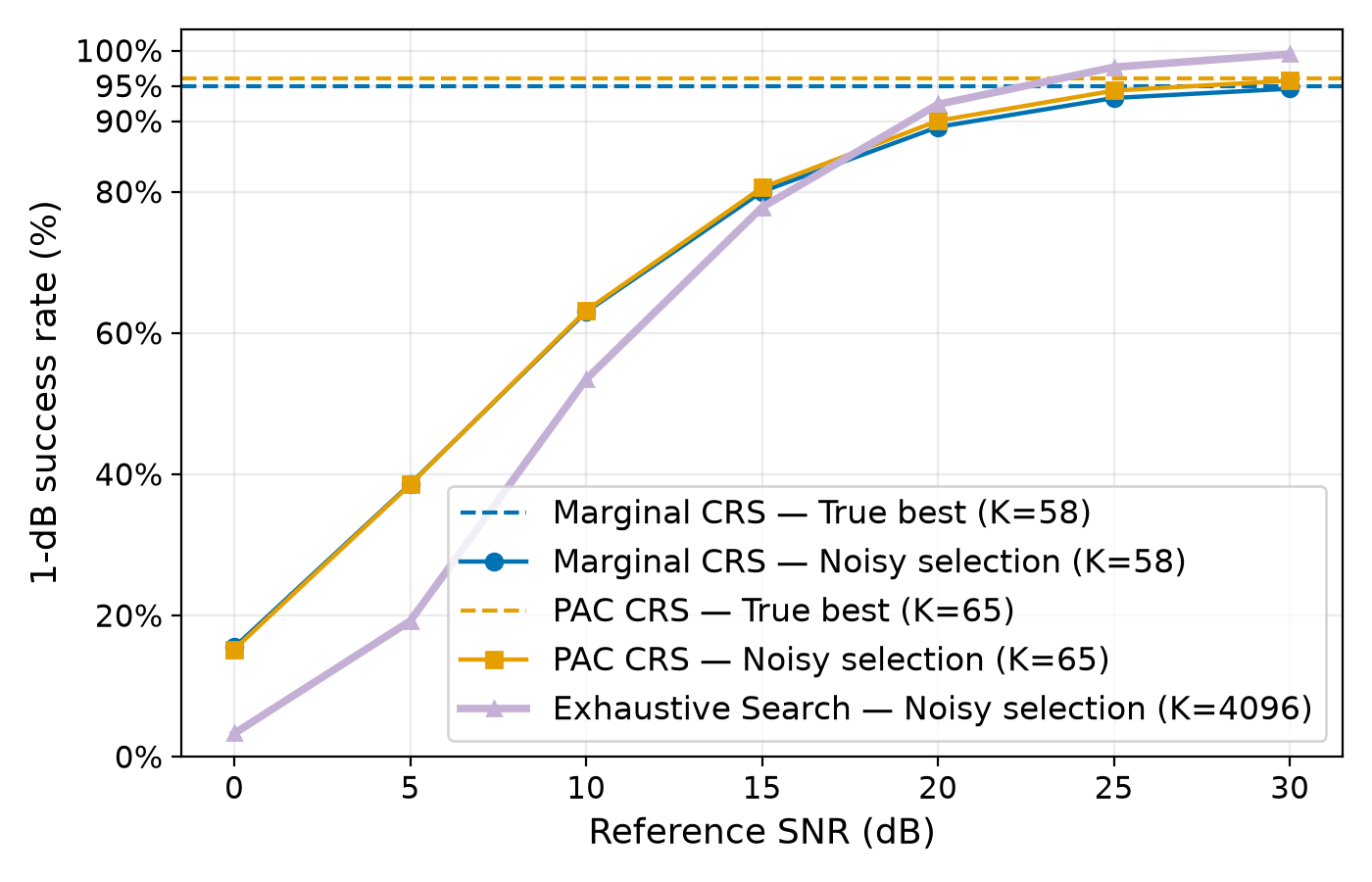}
\caption{Success rate of selecting a beam pair within
1~dB of the noiseless exhaustive DFT optimum versus
reference SNR. Solid curves show the success rates
with noisy pilots. Dashed lines indicate the noiseless
empirical coverage of the shared subsets obtained by
marginal and PAC calibration, containing 58 and 65 beam
pairs, respectively. Exhaustive search probes all
4,096 beam pairs.}
\label{fig:noisy-pilots}
\end{figure}

\paragraph{Probability of near-optimal selection.}
Fig.~\ref{fig:noisy-pilots} shows that the relative
performance of CRS and exhaustive search depends on the
reference SNR.

At a reference SNR of 10~dB, marginal and PAC CRS select
a 1~dB-near-optimal beam pair in 63.01\% and 63.19\% of
trials, respectively, compared with 53.45\% for exhaustive search. When thousands of noisy measurements are compared,
a beam pair with low true gain may have the highest
measured power due to noise. Probing only the shared
subset reduces the number of competing noisy measurements
and hence the likelihood of such errors.

At higher SNRs, the advantage of searching the full codebook
becomes more pronounced. 
At 20~dB, exhaustive search achieves a success rate of
92.39\%, compared with 89.19\% for marginal CRS and
90.06\% for PAC CRS.
At 30~dB, the corresponding probabilities are 99.50\%,
94.60\%, and 95.75\%, respectively. As measurement noise
decreases, the success probabilities of both CRS variants
approach their respective noiseless coverage levels.

Across all reference SNRs, marginal and PAC CRS require only
58 and 65 pilots per user, respectively, compared with
4,096 for exhaustive search. At equal energy per pilot,
both variants reduce the number of pilots and the total
pilot energy per user by more than 98\%. At low SNRs,
these savings are accompanied by a higher probability of
near-optimal selection.

\begin{figure}[htbp]
\centering
\includegraphics[width=0.65\linewidth]{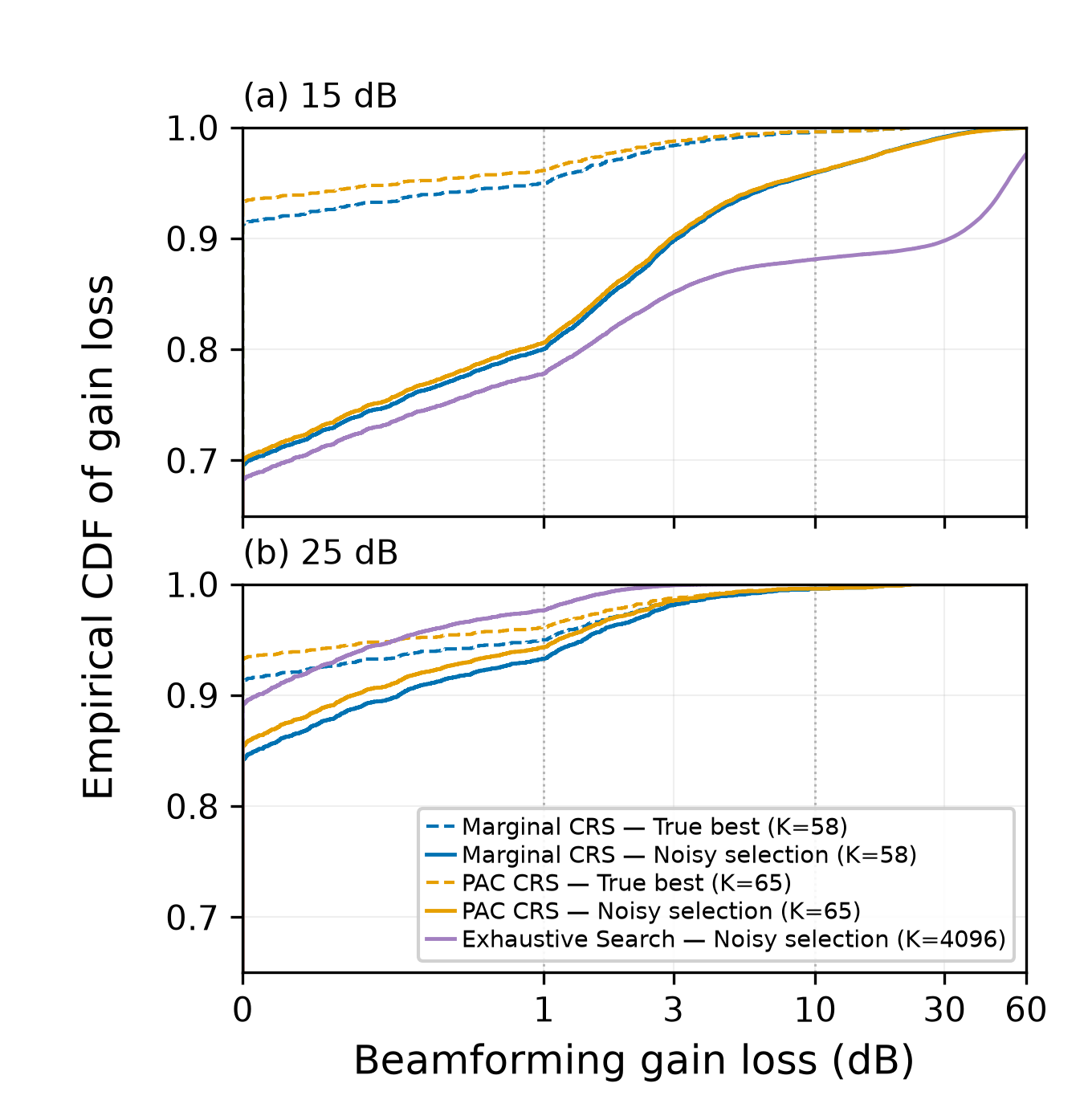}
\caption{Empirical CDF of the true gain loss relative to
the noiseless exhaustive DFT optimum at reference SNRs of (a) 15, and (b) 25~dB.
Each solid curve pools 2,300$\times$100 individual selections.
Dashed curves correspond to noiseless selection within the
same Greedy CRS subsets.
The CDF at the dotted 1~dB line gives the corresponding
success probability in Fig.~\ref{fig:noisy-pilots}.
The horizontal scale is linear up to 1~dB and logarithmic
thereafter. Losses above 60~dB remain in the denominator.}
\label{fig:loss-cdf}
\end{figure}

\paragraph{Distribution of gain loss.}
The probability of near-optimal selection alone does not
indicate the severity of the loss when the selected pair
falls outside the 1~dB tolerance. 
We therefore examine the full distribution of gain loss
in Fig.~\ref{fig:loss-cdf}.

At a reference SNR of 15~dB, the three methods achieve
similar probabilities of selecting a 1~dB-near-optimal
pair. However, exhaustive search incurs losses exceeding
10~dB more frequently than either CRS variant.
This difference illustrates how methods with similar
near-optimal selection probabilities can exhibit substantially
different loss distributions.

At 25~dB, the gain-loss distributions of both CRS variants
approach their noiseless counterparts, indicating that the
remaining losses increasingly reflect the restriction to
the learned subsets.
}

\FloatBarrier
\section{Conclusion}
We studied how to learn a small subset of transmit--receive beam pairs
that can be shared across users without requiring user-specific side
information or online model inference.
Our approach ranks beam pairs offline and uses conformal
calibration to determine how many pairs to include in the shared subset
for a prescribed gain-loss tolerance and coverage target. 
We established
finite-sample marginal and PAC coverage guarantees, derived bounds on
the subset size under marginal calibration, and showed that greedy
ranking achieves a constant-factor approximation to the maximum coverage
attainable at each probing budget.
The separation of offline subset learning from online beam selection makes the approach interpretable, computationally inexpensive online, and simple to deploy.

In the DeepMIMO study, a shared subset of 58 out of 4,096 beam
pairs achieved 95.0\% empirical coverage at a 1~dB gain tolerance
across 2,300 test users with noiseless pilots, reducing the number
of pilots per user by 98.6\% relative to exhaustive search.
With noisy pilots, restricting the search to the shared subset
reduces the chance that a weak beam pair ranks first due to noise.
At a reference SNR of 10~dB, the same 58-pair subset yielded a
1~dB-near-optimal beam pair in 63.0\% of trials, compared with
53.5\% for exhaustive search.

\appendix
\section{Proofs}\label{app:proofs}

Throughout the appendix, we use the following shorthand notation.
Let $\mathcal D_{\mathrm{tr}}$ denote the training channel realizations
$\theta^{\mathrm{tr}}_1,\ldots,\theta^{\mathrm{tr}}_{|\mathcal D_{\mathrm{tr}}|}$.
Given a ranking $(b_1,\ldots,b_M)$ constructed from
$\mathcal D_{\mathrm{tr}}$, write
\begin{equation}\label{eq:prefix}
\mathcal A_\ell:=\{b_1,\ldots,b_\ell\},
\qquad \ell=1,\ldots,M.
\end{equation}

We define the fallback $\mathcal A_\infty := \mathcal B$.
These subsets form a nested family
\(
\mathcal A_1 \subseteq \mathcal A_2 \subseteq \cdots
\subseteq \mathcal A_M \subseteq \mathcal A_\infty.
\)

\begin{lemma}[Monotone coverage]
\label{lem:monotone}
For every $\theta$ and every
$\ell\in\{1,\ldots,M,\infty\}$,
\[
\{\mathcal A_\ell \cap \mathcal N_\epsilon(\theta)
\neq \emptyset\}
=
\{S(\theta)\leq \ell\}.
\]
\end{lemma}

\begin{proof}
For finite $\ell$, the equivalence follows directly
from the definition of $S(\theta)$ in~\eqref{eq:beam-hit-rank}.
For $\ell=\infty$, both events hold since
$\mathcal A_\infty=\mathcal B$.
\end{proof}

\begin{lemma}[Order statistics under exchangeability]\label{lem:quantile}
Let $Z_1,\dots,Z_{N+1}$ be exchangeable random variables in $\mathbb{R}\cup\{+\infty\}$ (ties allowed), and let $Z^{(N)}_{(m)}$ be the $m$-th smallest of $Z_1,\dots,Z_N$, $1\le m\le N$. Then $\Prob(Z_{N+1}\le Z^{(N)}_{(m)})\ge m/(N+1)$.
\end{lemma}
\begin{proof}
Let $Z^{(N+1)}_{(m)}$ be the $m$-th smallest of all $N+1$ variables. Removing one element from a multiset cannot decrease its $m$-th smallest element, so $Z^{(N+1)}_{(m)}\le Z^{(N)}_{(m)}$. Hence $\{Z_{N+1}\le Z^{(N+1)}_{(m)}\}\subseteq\{Z_{N+1}\le Z^{(N)}_{(m)}\}$. At least $m$ indices $i$ satisfy $Z_i\le Z^{(N+1)}_{(m)}$, so $\sum_{i=1}^{N+1}\ind\{Z_i\le Z^{(N+1)}_{(m)}\}\ge m$. Since $Z^{(N+1)}_{(m)}$ is a symmetric function of $(Z_1,\ldots,Z_{N+1})$, exchangeability implies that the $N+1$ probabilities $\Prob(Z_i\le Z^{(N+1)}_{(m)})$ are equal. Taking expectations, each is at least $m/(N+1)$.
\end{proof}

\begin{proof}[Proof of \cref{thm:validity}]
Condition on $\mathcal{D}_{\mathrm{tr}}$; the nested family, and thus the map $\theta\mapsto S(\theta)$, is then fixed. Since $(\theta^{\mathrm{cal}}_1,\dots,\theta^{\mathrm{cal}}_N,\theta)$ are exchangeable, so are $Z_j:=S(\theta^{\mathrm{cal}}_j)$, $j\le N$, and $Z_{N+1}:=S(\theta)$. If $m\le N$, \cref{lem:quantile} gives $\Prob(S(\theta)\le\Lhat)\ge m/(N+1)\ge 1-\delta$. If $m>N$, then $\Lhat=\infty$ and $S(\theta)\le\Lhat$ surely. 
By \cref{lem:monotone},
\(
\{S(\theta)\leq\widehat L\}
=
\{\widehat{\mathcal A}\cap
\mathcal N_\epsilon(\theta)\neq\emptyset\}.
\)
\end{proof}

\begin{proof}[Proof of \cref{thm:pac}]
Condition on $\mathcal{D}_{\mathrm{tr}}$. If $m_\gamma=N+1$, then $\Lhat=\infty$ and $C(\infty)=1$. Otherwise let $\ell_0:=\max\{\ell\in\{0,1,\dots,M\}:C(\ell)<1-\delta\}$, which exists because $C(0)=0$. Since $C$ is non-decreasing on $\{0,\dots,L,\infty\}$ and $C(\infty)=1$, we have $C(\ell)<1-\delta\iff\ell\le\ell_0$. Therefore
\[
\begin{aligned}
\{C(\Lhat_\gamma)<1-\delta\}&=\{S_{(m_\gamma)}\le\ell_0\}\\
&=\{\#\{j:S_j\le\ell_0\}\ge m_\gamma\}.
\end{aligned}
\]
The count $\#\{j:S_j\le\ell_0\}$ is $\Bin(N,C(\ell_0))$ with $C(\ell_0)<1-\delta$. Binomial upper tails are non-decreasing in the success probability, so the probability of the event is at most $\Prob(\Bin(N,1-\delta)\ge m_\gamma)\le\gamma$. 
\end{proof}

\begin{proof}[Proof of \cref{thm:size}]
Condition on $\mathcal{D}_{\mathrm{tr}}$ and write $X_\ell:=\#\{j:S_j\le\ell\}\sim\Bin(N,C(\ell))$. Note $\Lhat\le\ell\iff X_\ell\ge m$, and $N(1-\delta)\le m\le N(1-\delta)+2$ because $m<(N+1)(1-\delta)+1$.

\emph{Upper bound.} Let $\ell_+:=\ell^\star(\delta-\eta-2/N)$. If $\ell_+=\infty$ there is nothing to prove. Otherwise $C(\ell_+)\ge1-\delta+\eta+2/N$, so $NC(\ell_+)-N\eta\ge N(1-\delta)+2\ge m$, and by Hoeffding's inequality
$\Prob(\Lhat>\ell_+)=\Prob(X_{\ell_+}<m)\le\Prob(X_{\ell_+}<NC(\ell_+)-N\eta)\le e^{-2N\eta^2}$.

\emph{Lower bound.} Let $\ell_-:=\ell^\star(\delta+\eta)-1$. If $\ell_-<1$ there is nothing to prove. Otherwise $C(\ell_-)<1-\delta-\eta$ by minimality of $\ell^\star$, and
$\Prob(\Lhat\le\ell_-)=\Prob(X_{\ell_-}\ge m)\le\Prob(X_{\ell_-}\ge NC(\ell_-)+N\eta)\le e^{-2N\eta^2}$.
A union bound over the two events completes the proof.
\end{proof}

\begin{proof}[Proof of \cref{thm:greedy}]
Let the ranking be given by Alg.~\ref{alg:greedy}.
For a fixed subset $\mathcal A\subseteq\mathcal B$, define the empirical coverage of $\mathcal A$ as
\begin{equation*}
\widehat{\operatorname{Cov}}(\mathcal A)
=
\frac{1}{|\mathcal D_{\mathrm{tr}}|}
\sum_{\theta\in\mathcal D_{\mathrm{tr}}}
\mathbf 1\{
\mathcal A\cap N_\epsilon(\theta)\neq\varnothing
\}.
\end{equation*}
which is an average of $|\mathcal D_{\mathrm{tr}}|$ i.i.d.\ indicators with mean
$\operatorname{Cov}(\mathcal A)$.
There are at most $|\mathcal B|^K$ subsets of size $K$.
By Hoeffding's inequality and a union bound over these subsets,
\begin{equation}\label{eq:greedy-concentration}
\begin{aligned}
&\Pr\left\{
\max_{|\mathcal A|=K}
\left|\widehat{\operatorname{Cov}}(\mathcal A)
-\operatorname{Cov}(\mathcal A)\right|>\tau_K
\right\}
\\&\qquad\le
2|\mathcal B|^K
e^{-2|\mathcal D_{\mathrm{tr}}|\tau_K^2}
=\frac{\rho}{2K^2}.
\end{aligned}
\end{equation}
Since $\sum_{K=1}^{\infty}1/(2K^2)=\pi^2/12<1$,
a further union bound over $K$ gives, with probability at least $1-\rho$, $\left|\widehat{\operatorname{Cov}}(\mathcal A)
-\operatorname{Cov}(\mathcal A)\right|\le\tau_K$
simultaneously for all $K$ and all subsets $\mathcal A$ of size $K$.

Empirical coverage is a monotone submodular function of
$\mathcal A$, as it is a coverage function. Hence, the first $K$
beam pairs in the greedy ranking satisfy
\(
\widehat{\operatorname{Cov}}(\cA_K^{\mathrm{greedy}})
\ge\left(1-\frac1e\right)
\max_{|\mathcal A|\le K}
\widehat{\operatorname{Cov}}(\cA_K^{\mathrm{greedy}})
\)
by the classical greedy approximation guarantee
of~\cite{nemhauser1978analysis}.
Let $\mathcal A_K^\star$ be a subset of size $K$ attaining $\mathrm{OPT}_K$, which exists by monotonicity.
Combining above yields $\operatorname{Cov}(\cA_K^{\mathrm{greedy}})\ge \widehat{\operatorname{Cov}}(\cA_K^{\mathrm{greedy}})-\tau_K \ge \left(1-\frac1e\right)
\widehat{\operatorname{Cov}}(\mathcal A_K^\star)-\tau_K \ge \left(1-\frac1e\right)
(\mathrm{OPT}_K-\tau_K)-\tau_K \ge \left(1-\frac1e\right)\mathrm{OPT}_K-2\tau_K$.
\end{proof}

\begin{proof}[Proof of \cref{prop:robust}]
Let $\mathcal G$ denote the event that
$\max_{b\in\mathcal B}|\widehat G_\theta(b)-G_\theta(b)|
\leq\eta/2$ for the test realization $\theta$.
On $\mathcal G$, for every nonempty subset
$\mathcal A\subseteq\mathcal B$,
\[
\begin{aligned}
\max_{b\in\mathcal B}G_\theta(b)
-\max_{b\in\mathcal A}G_\theta(b)\leq
\max_{b\in\mathcal B}\widehat G_\theta(b)
-\max_{b\in\mathcal A}\widehat G_\theta(b)
+\eta.
\end{aligned}
\]
Since the scores computed from the estimated gains are
exchangeable, \cref{thm:validity} applied with tolerance
$\epsilon-\eta$ gives
\(
\Pr\!\left\{
\widehat{\mathcal A}\cap N_{\epsilon-\eta}(\theta)\neq\varnothing
\right\}\geq1-\delta.
\)
Combining the two inequalities with
$\Pr(\mathcal G^c)\leq\beta$ yields
\(
\Pr\!\left\{
\widehat{\mathcal A}\cap N_\epsilon(\theta)\neq\varnothing
\right\}\geq 1-\delta-\beta.
\)
\end{proof}

\begin{proof}[Proof of \cref{prop:weighted}]
\cite[Thm.~2 and Lemma~3]{tibshirani2019conformal} show that the weighted quantile with test weight $p_{N+1}=w(\theta)/(\sum_i w(\theta^{\mathrm{cal}}_i)+w(\theta))$ placed at $+\infty$ is valid under weighted exchangeability, which holds when the calibration data are i.i.d.\ from $P$ and the test point is from $P'$ with $dP'/dP=w$. Replacing $w(\theta)$ by $w_{\max}\ge w(\theta)$ lowers every partial sum $\sum_{j:S_j\le\ell}p_j$, so $\Lhat$ can only increase. By \cref{lem:monotone} coverage can only increase as well.
\end{proof}

\bibliographystyle{IEEEtran}
\bibliography{ref}

\end{document}